\documentclass[aps,prl,reprint,superscriptaddress,amsmath,amssymb,longbibliography,nofootinbib]{revtex4-2}
\usepackage{microtype,booktabs}
\usepackage{physics}
\usepackage{mathtools}
\usepackage{tcolorbox}
\usepackage{tikz}
\usepackage{float}
\definecolor{grayblue}{HTML}{4988C4}
\definecolor{graygreen}{RGB}{100,143,124}
\usepackage[colorlinks=true,allcolors=blue]{hyperref}
\hypersetup{
 pdftitle={All loop NMHV final-entry cluster adjacency from the Qbar equation},
 pdfauthor={Chia-Hao Hsu and Yu-tin Huang},
 pdfsubject={PRL Letter and complete supporting derivations}
}
\begin{document}
\title{All loop NMHV final-entry cluster adjacency from the
\texorpdfstring{$\bar Q$}{Qbar} equation}
\author{Chia-Hao Hsu}
\affiliation{Department of Physics and Center for Theoretical Physics,\\
  National Taiwan University, Taipei 10617, Taiwan}
\author{Yu-tin Huang}
\affiliation{Department of Physics and Center for Theoretical Physics,\\
  National Taiwan University, Taipei 10617, Taiwan}
\affiliation{Physics Division, National Center for Theoretical Sciences,
  Taipei 10617, Taiwan}
\affiliation{Max Planck--IAS--NTU Center for Particle Physics,\\
  Cosmology and Geometry, Taipei 10617, Taiwan}
\date{November 29, 2026}
\begin{abstract}
We show that BDS-like normalized NMHV amplitudes in planar
$\mathcal N=4$ super-Yang--Mills theory obey final-entry cluster
adjacency at all loop orders for $4\nmid n$. In the collinear
integrand of the $\bar Q$ equation, we pair each final letter
with a Yangian invariant whose five poles share a cluster with
that letter. Weak separation and five explicit mutation
sequences establish the common clusters before integration
against the loop-dependent scalar functions. We verify adjacency directly
on the complete two-loop nine-point symbol.
\end{abstract}
\maketitle

\section{Introduction}
\label{sec:letter-introduction}
Goncharov, Spradlin, Vergu and Volovich used the symbol to
simplify the two-loop six-point maximally helicity-violating
(MHV) remainder function~\cite{GSVV}. Symbol methods have since
become central to the amplitude bootstrap in planar
$\mathcal N=4$ super-Yang--Mills (SYM) theory~\cite{DDH,DPS}
(see Refs.~\cite{SteinmannReview,SAGEXBootstrap} for reviews).
Results include the eight-loop six-point MHV amplitude~\cite{DL8},
the five-loop seven-point MHV and next-to-MHV (NMHV)
symbols~\cite{HJLL} and, in QCD, the maximal-weight symbols of
the planar two-loop six-gluon MHV amplitudes~\cite{QCD6,QCD6All}.

In the MHV sector, the BDS-like normalized amplitude is a
single scalar function. At six and seven points, the $A_3$ and
$E_6$ cluster algebras furnish the nine- and forty-two-letter
alphabets, respectively~\cite{DDH,DPS,GGSVV}. The same cluster
structure appears to govern the order of the letters.
For example, the six-point Pl\"ucker coordinates
$\langle1245\rangle$ and $\langle2356\rangle$ describe overlapping
channels. The Steinmann relations forbid this pair in the first
two entries~\cite{SteinmannBoot}. Since the two coordinates share
no cluster, the cluster adjacency conjecture forbids them in
consecutive positions anywhere in the symbol~\cite{DFG}.

In the NMHV sector, each scalar function multiplies a five-bracket
Yangian invariant, or $R$-invariant. Linear identities among
five-brackets allow us to redistribute the scalar functions.
The final-entry adjacency conjecture asserts that one can choose
a representation in which each final letter and all five poles
of its $R$-invariant, including spurious poles, belong to a
single cluster~\cite{DFGBeyond,MSSV}.\footnote{At one loop this was
checked through nine points~\cite{MSSV}. For the dimensionally
regulated one-loop NMHV amplitude, adjacency to both entries in the
Pl\"ucker sector was proved for all $n$~\cite{ABP}. See also
Refs.~\cite{GP,ClusterTiles} for related results on Landau
singularities and BCFW tiles.}
The same six-point example illustrates this constraint.
Since $\langle2356\rangle$ is a pole of $[23456]$, the loop-function
of $[23456]$ in such a representation cannot have
$\langle1245\rangle$ as a final entry.

A final letter $\phi$ contributes a term proportional to
$\mathrm d\log\phi$ in the differential. This relates the
adjacency conjecture to the $\bar Q$ equation of Caron-Huot
and He~\cite{CH11,CHH}. At six and seven points, Drummond,
Foster and G\"urdo\u{g}an showed that the combinations of final
entries and $R$-invariants allowed by this equation admit an
adjacent representation~\cite{DFGBeyond}.

He, Li and Zhang derived the all-loop NMHV final-entry
conditions at arbitrary multiplicity, and they summarized the allowed combinations of five-brackets and
logarithms in Eqs. (2.16) $\sim$ (2.18) of Ref.~\cite{HLZ}. To establish
adjacency, one must find a representation in which each
irreducible factor of a logarithmic argument shares a cluster
with all five poles of the accompanying five-bracket.

In this Letter we show that \emph{final-entry cluster adjacency
holds to all loop orders} for BDS-like normalized NMHV amplitudes
with $4\nmid n$. We use the collinear residues entering the
final-entry analysis of Ref.~\cite{HLZ}. At fixed longitudinal
parameter $\tau$, we rewrite the kernels as sums of terms
\[
 [a\,b\,c\,d\,e]\,(\bar Q\log\phi)\,\mathrm d_\tau\log\psi\,,
\]
where $\phi$ depends only on the external kinematics. This
reorganization leaves the loop-dependent scalar loop-functions
unchanged. Weak separation and explicit mutations then give
the required common clusters at every loop order.

The argument applies to logarithmic
differentials even when an ordinary symbol is unavailable.
As an independent check, we verify adjacency on the complete
two-loop nine-point symbol of Ref.~\cite{HLZ} after conversion
to BDS-like normalization.

\section{Preliminaries and the \texorpdfstring{$\bar{Q}$}{Qbar} equation}
\label{sec:letter-framework}

\subsection{Amplitudes and cluster adjacency}
\label{sec:letter-definitions}
Let $\mathcal Z_i=(Z_i^a,\chi_i^A)$, $i=1,\ldots,n$, denote
projective momentum supertwistors, with twistor and $SU(4)$
indices $a,A=1,\ldots,4$. For a choice of homogeneous
representatives, the row space of the matrix
$Z=(Z_1\,\cdots\,Z_n)$ defines a point in
$\operatorname{Gr}(4,n)$. Left multiplication by
$\operatorname{GL}(4)$ changes the basis of this row space.
The maximal minors of $Z$ are the Pl\"ucker coordinates $\langle ijkl\rangle=\epsilon_{abcd}Z_i^aZ_j^bZ_k^cZ_l^d$. 
The NMHV Yangian invariants are the five-brackets, or
$R$-invariants~\cite{EH},
\begin{equation}
 [abcde]:=\frac{\delta^{0|4}(\chi_a\langle bcde\rangle+\mathrm{cyclic})}
 {\langle abcd\rangle\langle bcde\rangle\langle cdea\rangle
  \langle deab\rangle\langle eabc\rangle}.
 \label{eq:letter-fivebracket}
\end{equation}
We call the five Pl\"ucker coordinates in the
denominator the poles of $[abcde]$.

Planar $\mathcal N=4$ SYM amplitudes are ultraviolet finite
but infrared divergent. In the $\mathrm N^k\mathrm{MHV}$ sector
we use the BDS-normalized amplitude $R_{n,k}$ and its BDS-like
counterpart $\mathcal E_{n,k}$,
\begin{equation}
 R_{n,k}=\frac{\mathcal A_{n,k}}
 {\mathcal A_{n,0}^{\rm tree}\,\mathcal A_n^{\rm BDS}},
 \qquad \mathcal E_{n,k}=e^{-\frac14\Gamma_{\rm cusp}Y_n}R_{n,k}.
 \label{eq:letter-normalizations}
\end{equation}
Here $\mathcal A_n^{\rm BDS}$ denotes the Bern--Dixon--Smirnov
(BDS) ansatz for the $n$-point MHV amplitude with its tree
amplitude factored out~\cite{BDS}. We remove the common infrared
regulator after forming the ratio. For $4\nmid n$, the weight-two
dual-conformal function $Y_n$ is chosen so that the BDS-like
factor $\mathcal A_n^{\rm BDS}\exp(\Gamma_{\rm cusp}Y_n/4)$
depends only on adjacent two-particle Mandelstam
invariants~\cite{MSSV,GMSV}. With $g^2=g_{\rm YM}^2N_c/(16\pi^2)$,
the cusp anomalous dimension satisfies
$\Gamma_{\rm cusp}/4=g^2-\pi^2g^4/3+O(g^6)$~\cite{BES}.

We use the superscript $(L)$ for the coefficient of $g^{2L}$.
Following the leading-singularity decomposition of loop
integrands~\cite{ABCHT}, we write
\begin{equation}
 R_{n,k}=\sum_{L\geq0}g^{2L}R_{n,k}^{(L)},\qquad
 R_{n,k}^{(L)}=\sum_\mu\mathcal Y^\mu_{n,k}\,F_\mu^{(L)}(Z),
 \label{Rexp}
\end{equation}
where $\mathcal Y^\mu_{n,k}$ are Yangian invariants and the
$F_\mu^{(L)}$ are the loop-functions. For $k=1$, the six-term
identity among five-brackets makes this expansion nonunique.
Changing the normalization affects only the loop-functions.
We write
\begin{equation}
\begin{aligned}
 \mathcal E_{n,k}^{(L)}
 &=\sum_\mu\mathcal Y^\mu_{n,k}\,G_\mu^{(L)}(Z),\\
 \mathrm d\mathcal E_{n,k}^{(L)}
 &=\sum_{\mu,\nu}\mathcal Y^\mu_{n,k}\,
 \mathcal K_{\mu,\nu}^{(L)}\,\mathrm d\log\alpha_{\mu,\nu}.
\end{aligned}
 \label{eq:letter-coefficient-differential}
\end{equation}
The operator $\mathrm d$ acts on the
$G_\mu^{(L)}$ with the Yangian invariants held fixed.

\paragraph{Weak separation.}
The Pl\"ucker coordinates of
$\operatorname{Gr}(4,n)$ and certain polynomials in them are
cluster $\mathcal A$-coordinates~\cite{Scott}. Consecutive minors
$\langle i{-}1\,i\,i{+}1\,i{+}2\rangle$ are frozen and occur
in every cluster.

Let $I$ and $J$ denote the index sets of two Pl\"ucker
coordinates. They are \emph{weakly separated} if no four
cyclically ordered labels $a,b,c,d$ satisfy
\[
 a,c\in I\setminus J,\qquad b,d\in J\setminus I.
\]
Geometrically, after deleting the common labels, one can
separate the two sets by a chord of the circle of external
labels. 

Postnikov and Speyer proved that every pairwise weakly
separated collection of Pl\"ucker coordinates extends to a
cluster~\cite{OPS}. Any two poles of $[abcde]$ share three
labels and are therefore weakly separated~\cite{GP,MSSV19}.
Hence, if the final letter is a Pl\"ucker coordinate, checking
it against each pole separately suffices to place all six
coordinates in one cluster.

\paragraph{Quadratic letters.}
For a quadratic final letter $\alpha$, the Sklyanin bracket
provides a necessary test of compatibility with each pole $p$
of the accompanying five-bracket~\cite{GMSV}. We write $Z=(I_4\mid y)$ and use
\begin{equation}
 \{y_i^I,y_j^J\}
 =\frac12\bigl[\operatorname{sgn}(J-I)
              -\operatorname{sgn}(j-i)\bigr]y_i^J y_j^I,
 \label{skb}
\end{equation}
where $I,J=1,\ldots,4$ and $i,j=5,\ldots,n$. The bracket
extends to polynomials by the Leibniz rule. If $\alpha$ and
$p$ belong to a common cluster, their logarithmic bracket
is a constant half-integer,
\[
 \{\log\alpha,\log p\}
 =\frac{\{\alpha,p\}}{\alpha p}\in\tfrac12\mathbb Z.
\]

\subsection{The \texorpdfstring{$\bar{Q}$}{Qbar} equation}
\label{sec:letter-ward}
In momentum supertwistors the dual supersymmetry generators
take the form~\cite{CHH,HLZ}
\begin{equation}
 Q^a_A=\sum_i Z_i^a\frac{\partial}{\partial\chi_i^A},\qquad
 \bar Q_a^A=\sum_i\chi_i^A\frac{\partial}{\partial Z_i^a}.
 \label{eq:letter-generators}
\end{equation}
Both generators annihilate the tree amplitude $R_{n,k}^{\rm tree}$.
At loop level, $Q$ remains an exact symmetry of $R_{n,k}$,
while $\bar Q$ acquires a collinear anomaly~\cite{CHH},
\begin{equation}
\begin{aligned}
 \bar Q_a^A R_{n,k}
 ={}&\frac{\Gamma_{\rm cusp}}4\operatorname*{Res}_{\epsilon=0}
 \int_0^\infty(\mathrm d^{2|3}\mathcal Z_{n+1})_a^A\\
 &\times\left[R_{n+1,k+1}-R_{n,k}R_{n+1,1}^{\rm tree}\right]
 +\mathrm{cyclic}.
\end{aligned}
 \label{eq:letter-ward}
\end{equation}
The above is referred to as $\bar{Q}$ equation. Note that the extra
particle is inserted between $n$ and $1$ for the term in the square bracket. The cyclic sum runs
over the other edges. The subtraction involves the NMHV tree
amplitude
$R_{n+1,1}^{\rm tree}=\sum_{i<j}
[1\,i\,i{+}1\,j\,j{+}1]$.
The factor $R_{n,k}$ is independent of the insertion variables
and can be taken outside the integral. Since
$\Gamma_{\rm cusp}/4$ starts at order $g^2$, the equation
at loop order $L$ involves only amplitudes of orders $\ell<L$.

We parametrize the collinear limit by~\cite{HLZ}
\begin{equation}
 Z_{n+1}=Z_n-\epsilon Z_{n-1}
          +C\epsilon\tau Z_1+C'\epsilon^2Z_2,
 \label{eq:letter-collinear}
\end{equation}
where $\tau\in(0,\infty)$ and
\begin{equation}
 C=\frac{\langle n-1\,n\,2\,3\rangle}{\langle n\,1\,2\,3\rangle},
 \qquad
 C'=\frac{\langle n-2\,n-1\,n\,1\rangle}
 {\langle n-2\,n-1\,2\,1\rangle}.
 \label{eq:letter-collinear-constants}
\end{equation}
In the parametrization \eqref{eq:letter-collinear}, the bosonic
part of the residue integral becomes
\begin{equation}
C(\bar n)_a\operatorname*{Res}_{\epsilon=0} \int \epsilon\,
 \mathrm d\epsilon\,\int_{0}^{\infty} \mathrm d\tau\,,
 \label{eq:letter-measure}
\end{equation}
where 
$(\bar n)_a=\epsilon_{abcd}Z_{n-1}^bZ_n^cZ_1^d$. The remaining fermionic measure is $(\mathrm d^3\chi_{n+1})^A$.

At fixed $\tau$, the coefficient of $\mathrm d\epsilon/\epsilon$
can contain powers of $\log\epsilon$. For the full insertion,
Caron-Huot and He traced their cancellation upon $\tau$
integration to the protected energy of the zero-momentum
fermion in the Wilson-loop OPE. The subtraction in
\eqref{eq:letter-ward} cancels the endpoint divergences
(Secs.~6.2 and 6.3 of Ref.~\cite{CHH}).

\subsection{The \texorpdfstring{$\mathrm N^2\mathrm{MHV}$}{N2MHV} source and the all-loop result}
\label{sec:letter-source}
For an NMHV amplitude, the first term in the integrand of
\eqref{eq:letter-ward} involves the source
\begin{equation}
 R_{n+1,2}^{(\ell)}
 =\sum_\mu\mathcal{Y}^\mu_{n+1,2}F_\mu^{(\ell)}.
 \label{eq:letter-source}
\end{equation}
Up to cyclic rotations, the $\mathcal Y^\mu_{n+1,2}$ fall into
13 rational families and one four-mass family with two algebraic
branches~\cite{HLZ,PositiveGrassmannian}. We give representatives
in Sec.~\ref{NNMHVY} of the Supplemental Material.

We follow the prescription used by He, Li and Zhang to derive
the all-loop NMHV final-entry conditions (Sec.~2.2 of
Ref.~\cite{HLZ}). At fixed $\tau$ we evaluate
\begin{equation}
 \operatorname*{Res}_{\epsilon=0}
 \int\epsilon\,\mathrm d\epsilon\,\mathrm d^3\chi_{n+1}
 \label{xemeasure}
\end{equation}
on each Yangian invariant $\mathcal Y^\mu_{n+1,2}$. The
collinear limits of the loop-functions $F_\mu^{(\ell)}$,
including their $\log\epsilon$ dependence, enter as weights
in the longitudinal integral. We keep the divergences
until the contributions to the $\bar{Q}$ equation are combined.

\emph{Final-entry adjacency at all loop orders.}
\label{statement}
For $L\geq1$ and $4\nmid n$, the differential
of the BDS-like normalized NMHV amplitude admits a representation
\begin{equation}
 \mathrm d\mathcal E_{n,1}^{(L)}
 =
 \sum_{\mu,\nu}
 \mathcal Y_{n,1}^{\mu}\,
 \mathcal K_{\mu,\nu}^{(L)}(Z)\,
 \mathrm d\log\alpha_{\mu,\nu},
 \label{eq:letter-result}
\end{equation}
in which each irreducible letter $\alpha_{\mu,\nu}$ and all five
poles of $\mathcal Y_{n,1}^{\mu}$ belong to a single cluster. We factor products and
ratios inside the logarithms before testing compatibility.

For pure multiple polylogarithms (MPLs), the recursion
\begin{equation}
    \mathrm dF=\sum_\mu F^\mu\,\mathrm d\log a_\mu
  \ \Longrightarrow \
 \mathcal S(F)=\sum_\mu\mathcal S(F^\mu)\otimes a_\mu
\end{equation}
identifies the $\alpha_{\mu,\nu}$ as symbol final entries when
the $\mathcal K_{\mu,\nu}^{(L)}$ have weight $2L{-}1$.
More generally, the result concerns the logarithmic
representation obtained from the collinear integral, even
when the loop-functions lie outside the MPL function space.

\section{Derivation of the adjacent representation}

The $\bar Q$ equation constrains final entries because $\bar Q$
annihilates every five-bracket~\cite{HLZ}. Thus \eqref{Rexp}
gives
\begin{equation}
 \bar Q R_{n,1}^{(L)}
 =
 \sum_\mu\mathcal Y_{n,1}^{\mu}\,
 \bar Q F_\mu^{(L)}.
\end{equation}
For a loop-function with
$\mathrm dF_\mu^{(L)}=\sum_\nu B_{\mu,\nu}^{(L)}
\mathrm d\log\alpha_{\mu,\nu}$, the chain rule gives
\begin{equation}
 \bar Q F_\mu^{(L)}
 =
 \sum_\nu B_{\mu,\nu}^{(L)}\,
 \bar Q\log\alpha_{\mu,\nu}.
\end{equation}
Notice that when $\bar{Q}$ is multiplied by a
five-bracket, the resulting operator has a kernel. For example~\cite{HLZ},
\[
 [abcde]\,\bar Q\log
 \frac{\langle abcd\rangle}{\langle abce\rangle}=0.
\]
Such identities will be frequently used to restore cross-ratios.  

We first focus on the first term in the square bracket of \eqref{eq:letter-ward}. We now extract the logarithmic derivatives from the collinear
integral. After the fermionic integration and
taking the residue, we absorb rational prefactors into the
arguments of the logarithms. A source at order $\ell<L$ then
contributes terms of the form
\begin{equation}
 \mathcal Y_{n,1}^{\mu}\,
 \bar Q\log\alpha_{\mu,\nu}
 \int_0^\infty
\left( \mathrm d_\tau\log r_{\mu,\nu}(\tau,Z)\right)\,
 F^{(\ell)}(\tau,Z)\,.
 \label{eq:proof-logarithmic-source}
\end{equation}
The letter $\alpha_{\mu,\nu}$ depends only on the external twistors. 

We first construct this representation for the
$\mathrm N^2\mathrm{MHV}$ source and test its external
letters against the five poles. We then combine the tree
subtraction with the variation of the BDS-like normalization
to determine which additional letters survive.

\subsection{Logarithmic form of the collinear residues}

\paragraph{A rational example.}
\label{example}
The rational prefactors in the residues of Ref.~\cite{HLZ} can
obscure adjacency. Consider the generic configuration of
case~1.2 in Appendix~A of that reference. For the purpose of the
collinear residue the source can be represented by
\begin{equation}
     [i_1i_2i_3i_4n][i_1\,m\,i_4\,n\,n{+}1],
\end{equation}
where
\begin{equation}
     \mathcal Z_m=\mathcal Z_{i_3}-\lambda\mathcal Z_{i_4},
 \qquad
 \lambda=\frac{\langle i_1i_2i_3n\rangle}
               {\langle i_1i_2i_4n\rangle},
\end{equation}
and $1{<}i_1{<}i_2{<}i_3{<}i_4{<}n{-}1$. With $X=Z_n\wedge(Z_{n-1}{-}C\tau Z_1)$ and
$\langle\bar n j\rangle=\langle n{-}1\,n\,1\,j\rangle$,
the residue contains the rational factor
\begin{equation}
    \mathcal{H}(\tau)=
 \frac{\langle Xi_1i_3\rangle}
      {\langle Xi_1i_3\rangle-\lambda\langle Xi_1i_4\rangle}.
\end{equation}
With the full collinear measure of \eqref{eq:letter-measure}, the residue is
\begin{equation}
\begin{aligned}
 [i_1i_2i_3i_4n]\,\mathcal H(\tau)\Biggl[
 &\mathrm d_\tau\log
 \frac{\langle Xi_1i_3\rangle}{\langle Xi_3i_4\rangle}\,
 \bar Q\log
 \frac{\langle\bar n i_3\rangle}{\langle\bar n i_1\rangle}
 \\
 {}+{}&
 \mathrm d_\tau\log
 \frac{\langle Xi_3i_4\rangle}{\langle Xi_1i_4\rangle}\,
 \bar Q\log
 \frac{\langle\bar n i_4\rangle}{\langle\bar n i_1\rangle}
 \Biggr].
 \label{eq: FiveH}
\end{aligned}
\end{equation}
The first term appears to violate adjacency. The pole
$\langle i_4\,n\,i_1\,i_2\rangle$ and the putative letter
$\langle\bar n i_3\rangle$ share only $n$. The labels
$1,i_1,i_3,i_4$ alternate between the two set differences.

Using the Schouten identity relating the two $\mathrm d_\tau\log$ terms in \eqref{eq: FiveH}, together with $[i_1i_2i_3i_4n]\,\bar Q\lambda=0$, we absorb $\mathcal H(\tau)$ into the logarithms at fixed $\tau$. We then multiply the resulting
one-form by the original loop function $F_\mu^{(\ell)}(\tau,Z)$
and integrate over $\tau$ to obtain
\begin{equation}
\begin{aligned}
 [i_1i_2i_3i_4n]\int_0^\infty F_\mu^{(\ell)}
 \Bigg[
 &\mathrm d_\tau\log
 \frac{\langle Xi_1i_3\rangle-\lambda\langle Xi_1i_4\rangle}
      {\langle Xi_3i_4\rangle}
 \\
 &\quad\times\bar Q\log
 \frac{\langle\bar n i_3\rangle-\lambda\langle\bar n i_4\rangle}
      {\langle\bar n i_1\rangle}
 \\
 &+\mathrm d_\tau\log
 \frac{\langle Xi_3i_4\rangle}{\langle Xi_1i_4\rangle}
 \bar Q\log
 \frac{\langle\bar n i_4\rangle}{\langle\bar n i_1\rangle}
 \Bigg]\,.
 \label{eq:letter-example-image}
\end{aligned}
\end{equation}
The Pl\"ucker coordinate $\langle\bar n i_3\rangle$
now enters only through the irreducible quadratic letter
\begin{equation}
    \langle i_1i_2i_4n\rangle\langle\bar n i_3\rangle
 -\langle i_1i_2i_3n\rangle\langle\bar n i_4\rangle.
 \label{degree2}
\end{equation}
Up to sign, this is the third numerator in Eq.~(B.2) of
Ref.~\cite{HLY}. Section~\ref{reorganize} shows how it arises
with the original scalar coefficient at fixed $\tau$.

\paragraph{Four-mass boxes.}
The four-mass sector introduces no new final-entry pairings.
In the convention of Eq.~(3.5) of Ref.~\cite{HLZ}, the two
branches are
\begin{equation}
\begin{aligned}
 f_{a,b,c,d}^{\pm}
 ={}&\frac{1-u-v\pm\Delta}{2\Delta}
 [\alpha_{\pm}\,b{-}1\,b\,c{-}1\,c]\\
 &\times[\gamma_{\pm}\,d{-}1\,d\,a{-}1\,a],
\end{aligned}
\label{eq:fm-branches}
\end{equation}
with $u,v,\Delta$ and the two solutions defined in
Sec.~\ref{NNMHVY}. Suppressing the corner labels and loop order,
we allow independent scalar coefficients $F_\pm$ and write
\begin{equation}
\begin{aligned}
 f^+F_+ + f^-F_-={}&(f^++f^-)\frac{F_++F_-}{2}\\
                   &+(f^+-f^-)\frac{F_+-F_-}{2}.
\end{aligned}
\label{eq:prl-independent-branches}
\end{equation}
The common denominator $2\Delta$ implies that root exchange
sends $f^+$ to $-f^-$. Before the collinear limit, the global
residue theorem reduces $f^+-f^-$ to eight rational
invariants~\cite{PositiveGrassmannian}. For $f^++f^-$ the square
root can enter the longitudinal integral, while the external
$\bar Q\log$ arguments factor into the same Pl\"ucker and
quadratic letters as in the rational sector~\cite{HLZ}.
Section~\ref{4mbintegral} for more detail.

\subsection{Testing the final letters}
The external letters are either Pl\"ucker coordinates or
quadratic polynomials in them. In the first case we check weak
separation from each pole as in Sec.~\ref{sec:letter-definitions}. Up to cyclic relabeling, the quadratic cases reduce to three configurations on seven labels and two on eight labels. For each configuration, an explicit mutation sequence gives a cluster containing the quadratic letter and all five poles of its five-bracket. The inclusion lemma of Even-Zohar et al.~\cite{ClusterTiles} extends these constructions to arbitrary multiplicity.
\subsection{Subtraction and BDS-like normalization}
\label{sec:letter-reconstruction}
\label{sec:letter-normalization}
Two terms remain to be combined with the collinear source.
The $\bar{Q}$ equation subtracts the tree insertion, and the
variation of the exponential in \eqref{eq:letter-normalizations}
introduces $\bar QY_n$. Applying the product rule at loop
order $L$ gives
\begin{equation}
 \bar Q\mathcal E^{(L)}_{n,1}
 =\sum_{\ell+\ell'=L}c^{(\ell)}(Y_n)
 \bigl(\Phi^{(\ell')}-\Theta^{(\ell')}-R^{(\ell')}_{n,1}\bar QY_n\bigr),
 \label{QbarBDSlike}
\end{equation}
where the source and the subtraction are
\begin{equation}
 \Phi^{(\ell)}=\operatorname*{Res}_{\epsilon=0}
 \int_0^\infty \mathrm d^{2|3}\mathcal Z_{n+1}\,
 R^{(\ell)}_{n+1,2}+\mathrm{cyclic},
\end{equation}
\begin{equation}
 \Theta^{(\ell)}=R^{(\ell)}_{n,1}
 \sum_{\rm cyc}\operatorname*{Res}_{\epsilon=0}
 \int_0^\infty\mathrm d^{2|3}\mathcal Z_{n+1}\,
 R^{\rm tree}_{n+1,1}.
 \label{Theta}
\end{equation}
In the previous discussion we've established the cluster adjacency for $\Phi^{(\ell)}$.  
Expanding the overall factor
$(\Gamma_{\rm cusp}/4)\exp(-\Gamma_{\rm cusp}Y_n/4)$
in powers of $g^2$ gives the coefficients $c^{(\ell)}(Y_n)$,
with $c^{(0)}=0$ (Sec.~\ref{sec:perturbative}).

For the insertion between $n$ and $1$, $\Theta^{(\ell)}$
contains a sum over $2\leq j\leq n-3$ of
$\bar Q\log(\langle\bar n\,j+1\rangle/\langle\bar n j\rangle)$
multiplying the integrated kernel,
\begin{equation}
 \int_\delta^\Lambda\mathrm d_\tau\log
 \frac{\langle X\,j\,j{+}1\rangle}{\langle X\,1\,2\rangle}
 \label{eq:prl-tree-endpoint}
\end{equation}
and one boundary term,
\begin{equation}
 \bar Q\log\frac{\langle\bar n\,2\rangle}
                    {\langle\bar n\,n{-}2\rangle}
 \int_\delta^\Lambda\mathrm d_\tau\log
 \frac{\langle X\,n{-}2\,n{-}1\rangle}{\langle X\,1\,2\rangle}.
\end{equation}
The $\log\Lambda$ terms cancel between these contributions.
The $\log\delta$ terms telescope in the cyclic sum
(Sec.~\ref{sec:tree}). The nonfrozen part is
\begin{equation}
\begin{aligned}
 &\left.\Theta^{\ell}\right|_{\rm nonfrozen}\\
 ={}&R^{(\ell)}_{n,1}
 \sum_{j=1}^{n}\sum_{i=j+3}^{j+n-3}
 \log\frac{\expval{j \, j+1 \, i-1 \, i}\expval{j-1 \, j \, i \, i+1}}{\expval{j-1 \, j \,i-1 \, i}\expval{j\, j+1 \, i \, i+1}}
 \\
 &\qquad\times
 \bar Q_a^A\log\expval{j{-}1\,j\,j{+}1\,i}.
\end{aligned}
\label{eq:prl-standard-u}
\end{equation}
Exchanging the dummy indices $i$ and $j$ in the first line
of \eqref{QY} gives precisely the negative of
\eqref{eq:prl-standard-u} after multiplication by
$R^{(\ell)}_{n,1}$. Hence
\begin{equation}
 \left.(\Theta^{(\ell)}+R^{(\ell)}_{n,1}\bar QY_n)
 \right|_{\rm nonfrozen}=0.
 \label{eq: Cancel}
\end{equation}
The remaining letters are consecutive Pl\"ucker coordinates.
Since they are frozen, each belongs to every cluster
containing the poles of its accompanying five-bracket.

Since both the cluster adjacent property of $\Phi^{(\ell)}$ and the cancellation in \eqref{eq: Cancel} are independent of $\ell$, this establishes the property to all loop order.

\section{Discussion}
\label{sec:letter-discussion}
We have shown that, at every loop order and for every multiplicity
$n$ with $4\nmid n$, the differential of the BDS-like normalized
NMHV amplitude admits a representation in which each final letter
shares a single cluster with all five poles of its accompanying
Yangian invariant. Reorganizing the collinear residues of the
$\bar Q$ equation at fixed $\tau$ pairs each five-bracket with
an external logarithm before the $\tau$ integration. The loop
dependence enters \eqref{eq:proof-logarithmic-source} only through
the scalar weight, so the proof requires no assumption about
adjacency at lower loop orders.

Nine points provide a test beyond the finite cluster algebras
at six and seven points. In the basis $[ijkl9]$, weak separation
forces the coefficient of $[23569]$ ending in
$\langle8914\rangle$ to vanish. In the two-loop BDS-normalized
symbol~\cite{HLZ} this coefficient contains 1,812 nonzero
three-letter words. The change to BDS-like normalization
cancels every word. The same projection test succeeds for
all 435 nonfrozen final factors, including contributions
with algebraic letters in slots.

The restriction $4\nmid n$ enters through the normalization.
The cluster constructions themselves apply at eight points,
where a corresponding cancellation would require a separate
choice of normalization. Whether these methods also constrain
earlier entries or their relation to Landau
singularities~\cite{GP} remains open.

\section*{Acknowledgments}
We would like to thank Zong-si, Moore and Matteo Parisi for discussions. Chi Zhang for comments on the draft. Y.-t. Huang and Chia-Hao Hsu are supported by the National Science and Technology Council (NSTC) of Taiwan, Grant No. 112-2628-M-002-003-MY3 and
114-2923-M-002-011-MY5.

\clearpage
\onecolumngrid
\setcounter{page}{1}
\renewcommand{\thepage}{S\arabic{page}}
\setcounter{section}{0}
\setcounter{subsection}{0}
\setcounter{equation}{0}
\setcounter{figure}{0}
\setcounter{table}{0}
\renewcommand{\thesection}{S\arabic{section}}
\renewcommand{\thesubsection}{\thesection.\Alph{subsection}}
\makeatletter
\renewcommand{\p@subsection}{}
\makeatother
\renewcommand{\theequation}{S\arabic{equation}}
\renewcommand{\thefigure}{S\arabic{figure}}
\renewcommand{\thetable}{S\arabic{table}}
\renewcommand{\theHsection}{supp.\arabic{section}}
\renewcommand{\theHsubsection}{\theHsection.\arabic{subsection}}
\renewcommand{\theHequation}{supp.\arabic{equation}}
\renewcommand{\theHfigure}{supp.\arabic{figure}}
\renewcommand{\theHtable}{supp.\arabic{table}}
\fontsize{11}{13.6}\selectfont
\setlength{\parskip}{2pt}
\setlength{\emergencystretch}{1em}
\phantomsection
\pdfbookmark[0]{Supporting derivations}{supporting-start}

\begin{center}
{\large\bfseries Supplemental Material}\\[6pt]
\end{center}

\section{\texorpdfstring{$\mathrm N^2\mathrm{MHV}$}{N2MHV} Yangian invariants}
\label{NNMHVY}
The Grassmannian residue classification gives 13 rational
families and one algebraic family of $\mathrm N^2\mathrm{MHV}$
Yangian invariants~\cite{HLZ,PositiveGrassmannian}. We list one
representative of each family and include all cyclic images
when evaluating the collinear residues. We use projective
intersection notation, with
$(ij)\cap(klm)=Z_i\langle jklm\rangle-Z_j\langle iklm\rangle$.
In particular, a bracket involving an intersection can be
polynomial in the Pl\"ucker coordinates of the external twistors.
\begin{enumerate}
    \item
    $[i_1\,i_2\,
    (i_2i_3)\cap(i_4\,n\,n{+}1)\,
    (i_2i_3i_4)\cap(n\,n{+}1)\,
    n{+}1]\,
    [i_2\,i_3\,i_4\,n\,n{+}1]$

    \item
    $[i_1\,i_2\,
    (i_3i_4)\cap(i_5\,n\,n{+}1)\,
    (i_3i_4i_5)\cap(n\,n{+}1)\,
    n{+}1]\,
    [i_3\,i_4\,i_5\,n\,n{+}1]$

    \item
    $[i_1\,i_2\,i_3\,
    (i_3i_4i_5)\cap(n\,n{+}1)\,
    n{+}1]\,
    [i_3\,i_4\,i_5\,n\,n{+}1]$

    \item
    $[i_1\,i_2\,i_3\,
    (i_4i_5i_6)\cap(n\,n{+}1)\,
    n{+}1]\,
    [i_4\,i_5\,i_6\,n\,n{+}1]$

    \item
    $[i_1\,i_2\,i_3\,i_4\,n{+}1]\,
    [i_4\,i_5\,i_6\,n\,n{+}1]$

    \item
    $[i_1\,i_2\,i_3\,
    (i_4i_5)\cap(i_6\,n\,n{+}1)\,
    n{+}1]\,
    [i_4\,i_5\,i_6\,n\,n{+}1]$

    \item
    $[i_1\,i_2\,i_3\,
    (i_4i_5)\cap(i_6i_7i_8)\,
    (i_4i_5i_6)\cap(i_7i_8)]\,
    [i_4\,i_5\,i_6\,i_7\,i_8]$

    \item
    $[i_1\,i_2\,i_3\,i_4\,
    (i_4i_5i_6)\cap(i_7i_8)]\,
    [i_4\,i_5\,i_6\,i_7\,i_8]$

    \item
    $[i_1\,i_2\,i_3\,i_4\,i_9]\,
    [i_5\,i_6\,i_7\,i_8\,i_9]$

    \item
    $[i_1\,i_2\,i_3\,i_4\,
    (i_5i_6i_7)\cap(i_8i_9)]\,
    [i_5\,i_6\,i_7\,i_8\,i_9]$

    \item
    $[i_1\,i_2\,i_3\,i_4\,
    (i_5i_6)\cap(i_7i_8i_9)]\,
    [i_5\,i_6\,i_7\,i_8\,i_9]$
    \item
    $[i_1\,i_2\,i_3\,i_4\,i_5]\,
    [i_6\,i_7\,i_8\,i_9\,i_{10}]$
    \item
    $\varphi\,
    [i_1\,i_2\,i_3\,
    (i_4i_5)\cap(i_7i_8i_9)\,
    (i_4i_6)\cap(i_7i_8i_9)]\,
    [(i_4i_5)\cap(i_1i_2i_3)\,
    (i_4i_6)\cap(i_1i_2i_3)\,
    i_7\,i_8\,i_9]$\\
    Here
\begin{equation}
    \varphi =
    \frac{
        \langle i_4\,i_5\,
        (i_1i_2i_3)\cap(i_7i_8i_9)\rangle
        \langle i_4\,i_6\,
        (i_1i_2i_3)\cap(i_7i_8i_9)\rangle
    }{
        \langle i_1\,i_2\,i_3\,i_4\rangle
        \langle i_4\,i_7\,i_8\,i_9\rangle
        \langle i_5\,i_6\,
        (i_1i_2i_3)\cap(i_7i_8i_9)\rangle
    }.
\end{equation}
\item The four-mass family consists of the two branches
\label{4mb}
$f_{a,b,c,d}^{\pm}=\frac{1-u-v\pm\Delta}{2\Delta}
[\alpha_\pm\,b{-}1\,b\,c{-}1\,c]
[\gamma_\pm\,d{-}1\,d\,a{-}1\,a]$.
The cross ratios are
\begin{equation}
\begin{aligned}
 u&=\frac{\langle a{-}1\,a\,b{-}1\,b\rangle
          \langle c{-}1\,c\,d{-}1\,d\rangle}
         {\langle a{-}1\,a\,c{-}1\,c\rangle
          \langle b{-}1\,b\,d{-}1\,d\rangle},\qquad
 v=\frac{\langle b{-}1\,b\,c{-}1\,c\rangle
          \langle d{-}1\,d\,a{-}1\,a\rangle}
         {\langle a{-}1\,a\,c{-}1\,c\rangle
          \langle b{-}1\,b\,d{-}1\,d\rangle},
          \label{uv}
\end{aligned}
\end{equation}
and the square root distinguishing the branches is
\begin{equation}
 \Delta=\sqrt{(1-u-v)^2-4uv}.
\end{equation}
The pairs $(\alpha_\pm,\gamma_\pm)$ solve the Schubert problem
\begin{equation}
\begin{aligned}
 \alpha&=(a{-}1\,a)\cap(d\,d{-}1\,\gamma),\\
 \gamma&=(c{-}1\,c)\cap(b\,b{-}1\,\alpha).
 \label{Schubertp}
\end{aligned}
\end{equation}
\end{enumerate}

\section{Final entries from the \texorpdfstring{$\bar Q$}{Qbar} equation}
\label{Qbarlastentry}
We first consider a single bosonic function $F(Z)$.
For a pure MPL of weight $2L$, the differential has the
form~\cite{HLZ}
\begin{equation}
    \mathrm d F^{(2L)}
    =\sum_\mu G_\mu^{(2L-1)}\,\mathrm d\log\alpha_\mu,
\end{equation}
where the superscripts in this section denote transcendental
weight. Suppressing them, we have
\begin{equation}
    \frac{\partial F}{\partial Z_i^a}
    =
    \sum_\mu G_\mu
    \frac{\partial\log\alpha_\mu}{\partial Z_i^a}.
\end{equation}
The action of $\bar{Q}$ therefore gives
\begin{equation}
\begin{aligned}
    \bar{Q}_a^A F
    &=
    \sum_{i=1}^{n}\chi_i^A
    \frac{\partial F}{\partial Z_i^a}
    \\
    &=
    \sum_{i,\mu}
    \chi_i^A G_\mu
    \frac{\partial\log\alpha_\mu}{\partial Z_i^a}
    \\
    &=
    \sum_\mu G_\mu\,\bar{Q}_a^A\log\alpha_\mu.
\end{aligned}
\end{equation}
Conversely, for a scalar $F$, the $\chi_i^A$ are independent.
Matching their coefficients recovers the differential and hence
the final entries,
\begin{equation}
\begin{aligned}
    \bar{Q}_a^A F
    &=
    \sum_\mu G_\mu\,\bar{Q}_a^A\log\alpha_\mu\quad\Longrightarrow\quad
    \mathcal{S}(F)
    =
    \sum_\mu
    \mathcal{S}(G_\mu)\otimes\alpha_\mu.
\end{aligned}
\end{equation}

The logarithmic decomposition also makes sense for functions
outside the MPL space. In a representation
\begin{equation}
    \mathrm d F
    = \sum_\mu G_\mu\,\mathrm d\log\alpha_\mu,
\end{equation}
we call $\alpha_\mu$ the final letters of that representation.
The collinear construction restricts the form of the $G_\mu$.
For example, the contribution from the $(L-1)$-loop source
has the form
\begin{equation}
 G_\mu(Z)=\sum_\nu\int_0^\infty
 \left(\mathrm d_\tau\log r_{\mu,\nu}(\tau,Z)\right)\,
 F_\nu^{[L-1]}(\tau,Z),
\end{equation}
where the square bracket indicates the loop order of the
source and $\mathrm d_\tau$ differentiates only the kernel.
For a pure MPL integral of the expected weight, $G_\mu$ has
weight $2L-1$ and can be computed by symbol integration~\cite{LZ}.
The presence of a logarithmic kernel alone does not guarantee
purity. In particular, a residue may initially take the form
\begin{equation}
    G_\mu(Z)
    = \sum_\nu \int_0^\infty
     P_{\mu,\nu}(\tau,Z)\,\left(\mathrm d_\tau\log r_{\mu,\nu}(\tau,Z)\right)\,
     F_\nu^{[L-1]}(\tau,Z).
\end{equation}
The rational functions $P_{\mu,\nu}$ may be absorbed into
logarithmic arguments only after combining terms. This operation
can change which external letters appear, as the following
example shows.

\section{Logarithmic reorganization}
\label{reorganize}
We give the details of the rational example in the main text \ref{example},
corresponding to case~1.2 of Appendix~A of Ref.~\cite{HLZ}.
For $1<i_1<i_2<i_3<i_4<n-1$, set
$\mathcal Y=[i_1i_2i_3i_4n]$,
$X=Z_n\wedge(Z_{n-1}-C\tau Z_1)$,
$X_{rs}=\langle X\,i_r\,i_s\rangle$, and
$L_r=\langle\bar n\,i_r\rangle$. Define
\begin{equation}
 \lambda=\frac{\langle i_1i_2i_3n\rangle}
               {\langle i_1i_2i_4n\rangle},\qquad
 J=\mathrm d_\tau\log\frac{X_{13}-\lambda X_{14}}{X_{34}},
 \qquad
 \mathcal H=\frac{X_{13}}{X_{13}-\lambda X_{14}}.
\end{equation}
All the $\tau$ dependence are in $X_{rs}$.
We start with the collinear residue of
\begin{equation}
 -\frac{\langle i_1i_3n\,n{+}1\rangle\langle i_4i_1i_2n\rangle}
 {\langle i_1i_4n\,n{+}1\rangle\langle i_3i_1i_2n\rangle
 -\langle i_1i_3n\,n{+}1\rangle\langle i_4i_1i_2n\rangle}
[i_1i_2i_3i_4 n][i_1i_3i_4n\,n{+}1].
\label{bare}
\end{equation}
In the collinear limit the rational prefactor tends to
$\mathcal H$. The second five-bracket gives the following configuration and its
three boundary cases~\cite{HLZ},
\begin{equation}
[i_1\,i_3\,i_4\,n\,n{+}1]
\;\longrightarrow\;
\begin{cases}
\displaystyle
\mathrm{d}_\tau\log
\frac{\langle X\,i_1\,i_3\rangle}{\langle X\,i_3\,i_4\rangle}
\,\bar{Q}\log
\frac{\langle \bar{n}\,i_3\rangle}{\langle \bar{n}\,i_1\rangle}
+
\mathrm{d}_\tau\log
\frac{\langle X\,i_3\,i_4\rangle}{\langle X\,i_1\,i_4\rangle}
\,\bar{Q}\log
\frac{\langle \bar{n}\,i_4\rangle}{\langle \bar{n}\,i_1\rangle},
& 1<i_1 \text{ and } i_4<n-1,
\\[1.2em]
\displaystyle
\mathrm{d}_\tau\log
\frac{\langle X\,i_1\,i_3\rangle}
     {\langle X\,n{-}2\,n{-}1\rangle}
\,\bar{Q}\log
\frac{\langle \bar{n}\,i_3\rangle}{\langle \bar{n}\,i_1\rangle},
& 1<i_1 \text{ and } i_4=n-1,
\\[1.2em]
\displaystyle
\mathrm{d}_\tau\log
\frac{\langle X\,i_3\,i_4\rangle}{\langle X\,1\,2\rangle}
\,\bar{Q}\log
\frac{\langle \bar{n}\,i_4\rangle}{\langle \bar{n}\,i_3\rangle},
& 1=i_1 \text{ and } i_4<n-1,
\\[1.2em]
\displaystyle
\mathrm{d}_\tau\log
\frac{\langle X\,n{-}2\,n{-}1\rangle}{\langle X\,1\,2\rangle}
\,\bar{Q}\log
\frac{\langle \bar{n}\,2\rangle}{\langle \bar{n}\,i_3\rangle},
& 1=i_1 \text{ and } i_4=n-1.
\label{NMHVresult}
\end{cases}
\end{equation}
The arrow denotes \eqref{xemeasure}. For our consideration the collinear limit yields
\begin{equation}
    \mathcal Y\,\mathcal H\,\left(\mathrm d_\tau\log(\frac{X_{13}}{X_{34}}) \bar Q\log(\frac{L_3}{L_1})+\mathrm d_\tau\log(\frac{X_{34}}{X_{14}}) \bar Q\log(\frac{L_4}{L_1})\right).
     \label{badrep}
\end{equation}
The Schouten identity
\begin{equation}
 X_{13}L_4+X_{34}L_1-X_{14}L_3=0
 \label{schouten}
\end{equation}
relates the two longitudinal in \eqref{badrep}. Dividing by
$X_{34}$ and differentiating with respect to $\tau$ gives
\begin{equation}
 \mathrm d_\tau\log(\frac{X_{34}}{X_{14}})=-\frac{X_{13}L_4}{X_{14}L_3}\,\mathrm d_\tau\log(\frac{X_{13}}{X_{34}}).
\end{equation}
Substituting $X_{14}=(X_{13}L_4+X_{34}L_1)/L_3$ into $J$
and using the preceding relation, we find
\begin{equation}
 \mathcal H\,\mathrm d_\tau\log(\frac{X_{13}}{X_{34}})=\frac{L_3}{L_3-\lambda L_4}\,J,
 \qquad
 \mathcal H\,\mathrm d_\tau\log(\frac{X_{34}}{X_{14}})=\mathrm d_\tau\log(\frac{X_{34}}{X_{14}})-
       \frac{\lambda L_4}{L_3-\lambda L_4}\,J.
\end{equation}
Thus the expression in \eqref{badrep} becomes
\begin{equation}
 \mathcal Y\left[
 J\frac{L_3\bar Q\log(\frac{L_3}{L_1})-\lambda L_4\bar Q\log(\frac{L_4}{L_1})}{L_3-\lambda L_4}
 +\mathrm d_\tau\log(\frac{X_{34}}{X_{14}})\bar Q\log(\frac{L_4}{L_1})\right].
\end{equation}
The coefficient of $J$ involves an external derivative. In
contrast to $\mathrm d_\tau$, this derivative also acts on
$\lambda$, so that
\begin{equation}
 \frac{L_3\bar Q\log(\frac{L_3}{L_1})-\lambda L_4\bar Q\log(\frac{L_4}{L_1})}{L_3-\lambda L_4}
 =\bar Q\log\frac{L_3-\lambda L_4}{L_1}
 +\frac{L_4}{L_3-\lambda L_4}\,\bar Q\lambda.
\end{equation}
The final term drops out upon multiplication by $\mathcal Y$.
Indeed, $\lambda$ is a ratio of two poles of this five-bracket,
so the kernel relation~\cite{CHH} gives
\begin{equation}
 \mathcal Y\,\bar Q\lambda=0.
\end{equation}
Expanding $X_{rs}$, $L_r$, and $\lambda$ yields
\begin{equation}
\begin{aligned}
[i_1\,i_2\,i_3\,i_4\,n]\Bigg(
&\mathrm d_{\tau}\log
 \frac{
 \langle i_1i_2i_4n\rangle\langle Xi_1i_3\rangle
 -
 \langle i_1i_2i_3n\rangle\langle Xi_1i_4\rangle
 }{\expval{i_1i_2i_4n}\langle Xi_3i_4\rangle}
\bar Q\log
 \frac{
 \langle i_1i_2i_4n\rangle\langle\bar n\,i_3\rangle
 -
 \langle i_1i_2i_3n\rangle\langle\bar n\,i_4\rangle
 }{
 \langle i_1i_2i_4n\rangle\langle\bar n\,i_1\rangle
 }\\
&+\mathrm d_{\tau}\log
 \frac{\langle Xi_3i_4\rangle}{\langle Xi_1i_4\rangle}\,
 \bar Q\log
 \frac{\langle\bar n\,i_4\rangle}{\langle\bar n\,i_1\rangle}
\Bigg).
\label{eq:type12-explicit-rewritten}
\end{aligned}
\end{equation}
This identity holds before integration against the scalar
coefficient. In particular, the numerator of the first external
logarithm is the quadratic letter in \eqref{degree2}.

\section{Collinear calculation of the four-mass box}
\label{4mbintegral}
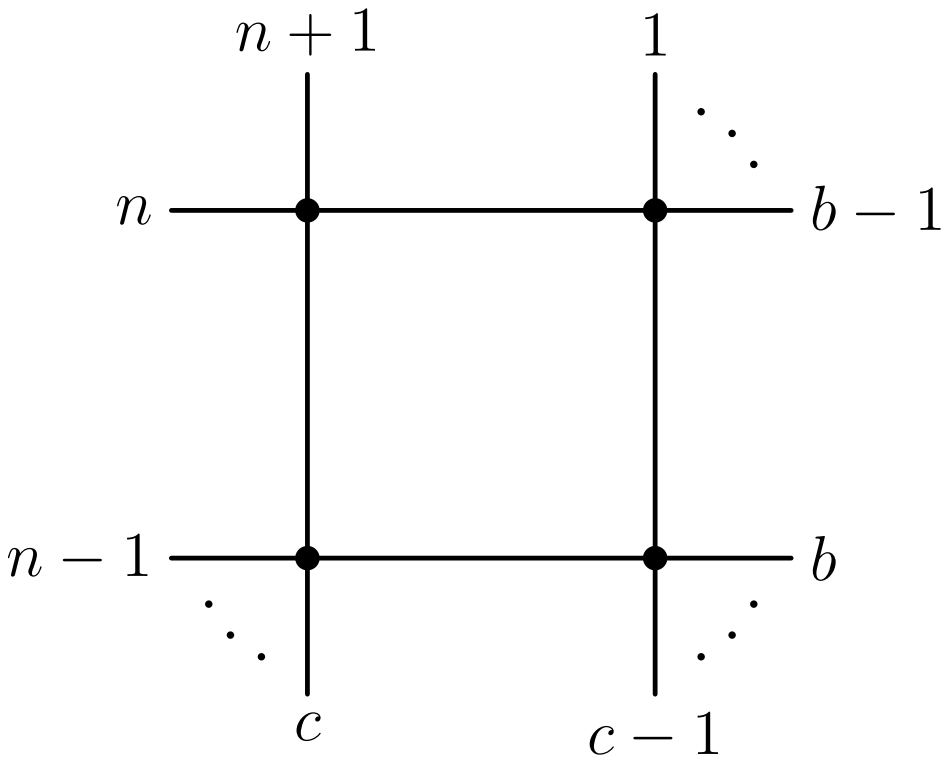
\begin{figure}[H]
    \centering
    \begin{tikzpicture}[
        line width=0.9pt,
        line cap=round,
        every node/.style={font=\large}
    ]
        \coordinate (TL) at (-1.15, 1.15);
        \coordinate (TR) at ( 1.15, 1.15);
        \coordinate (BR) at ( 1.15,-1.15);
        \coordinate (BL) at (-1.15,-1.15);

        \draw (TL) -- (TR) -- (BR) -- (BL) -- cycle;

        \draw (TL) -- ++(0,0.9) node[above] {$n+1$};
        \draw (TL) -- ++(-0.9,0) node[left] {$n$};

        \draw (TR) -- ++(0,0.9) node[above] {$1$};
        \draw (TR) -- ++(0.9,0) node[right] {$b-1$};
        \foreach \ang in {25,45,65}
            \fill ([shift={(\ang:0.72)}]TR) circle (0.7pt);

        \draw (BR) -- ++(0.9,0) node[right] {$b$};
        \draw (BR) -- ++(0,-0.9) node[below] {$c-1$};
        \foreach \ang in {-25,-45,-65}
            \fill ([shift={(\ang:0.72)}]BR) circle (0.7pt);

        \draw (BL) -- ++(0,-0.9) node[below] {$c$};
        \draw (BL) -- ++(-0.9,0) node[left] {$n-1$};
        \foreach \ang in {205,225,245}
            \fill ([shift={(\ang:0.72)}]BL) circle (0.7pt);

        \foreach \v in {TL,TR,BR,BL}
            \fill (\v) circle (2.3pt);

        \node at (0,-2.85) {};
    \end{tikzpicture}
    \caption{Four-mass box of $f_{1,b,c,n}$.}
    \label{fig:four-mass-box}
\end{figure}
\label{sec:fm-direct-ungauged}
Here we demonstrate how to compute the two branches under the operation \eqref{xemeasure}. Let's consider the condition
$2<b<b+1<c<c+1<n$:
\begin{equation}
\begin{aligned}
f^\sigma_{1,b,c,n}
={}&\frac{1-u-v+\sigma\Delta}{2\Delta}
[\alpha_\sigma\,b{-}1\,b\,c{-}1\,c][\gamma_\sigma\,n{-}1\,n\,n{+}1\,1],
\qquad \sigma=\pm1,
\label{f4mb}
\end{aligned}
\end{equation}
where
\begin{equation}
\begin{aligned}
u&=\frac{\expval{n{+}1\,1\,b{-}1\,b}
             \expval{c{-}1\,c\,n{-}1\,n}}
            {\expval{n{+}1\,1\,c{-}1\,c}
             \expval{b{-}1\,b\,n{-}1\,n}},\\
v&=\frac{\expval{b{-}1\,b\,c{-}1\,c}
             \expval{n{-}1\,n\,n{+}1\,1}}
            {\expval{n{+}1\,1\,c{-}1\,c}
             \expval{b{-}1\,b\,n{-}1\,n}},\\
\Delta&=\sqrt{(1-u-v)^2-4uv}.
\end{aligned}
\end{equation}
With $P_j=\expval{n{-}1\,n\,1\,j}$, the bosonic measure is
\begin{equation}
(\mathrm d^2Z_{n+1})_a
=C\epsilon(\bar n)_a\,\mathrm d\epsilon\wedge\mathrm d\tau.
\end{equation}

For the parametrization $\mathcal Z_{\alpha_\sigma}
=\mathcal Z_{n+1}+x_\sigma\mathcal Z_1$, the two solutions to the Schubert problem are
\begin{equation}
x_\sigma=\frac{\kappa+\eta+\sigma\expval{n{+}1\,1\,c{-}1\,c}
 \expval{b{-}1\,b\,n{-}1\,n}\,\Delta}{2\expval{n\,n{-}1\,
 ((c{-}1\,c)\cap(b\,b{-}1\,1))\,1}}
 \end{equation}
 with
 \begin{equation}
     \kappa=\expval{n{+}1\,n\,n{-}1\,
 ((c{-}1\,c)\cap(b\,b{-}1\,1))}, \qquad \eta=\expval{1\,n\,n{-}1\,
 ((c{-}1\,c)\cap(b\,b{-}1\,n{+}1))}
 \end{equation}
and
\begin{equation}
\mathcal Z_{\gamma_\sigma}
=\mathcal Z_{c-1}
-\frac{\expval{b{-}1\,b\,c{-}1\,\alpha_\sigma}}
       {\expval{b{-}1\,b\,c\,\alpha_\sigma}}\mathcal Z_c.
\end{equation}
The collinear expansions are
\begin{equation}
\begin{aligned}
x_+&=-C\epsilon\tau+O(\epsilon^2),\\
\mathcal Z_{\gamma_+}
&=\mathcal Z_J+O(\epsilon),\\
\mathcal Z_J
&=\mathcal Z_{c-1}
-\frac{\expval{b{-}1\,b\,c{-}1\,n}}
       {\expval{b{-}1\,b\,c\,n}}\mathcal Z_c,\\
\mathcal Z_{\gamma_-}
&=\mathcal Z_{c-1}-\frac{P_{c-1}}{P_c}\mathcal Z_c
+O(\epsilon^2).
\end{aligned}
\end{equation}
The minus branch has $x_-\to x_-^{(0)}\neq0$ generically, where
\begin{equation}
x_-^{(0)}=-\frac{
P_{c-1}\expval{b{-}1\,b\,c\,n}
-P_c\expval{b{-}1\,b\,c{-}1\,n}}
{P_{c-1}\expval{b{-}1\,b\,c\,1}
-P_c\expval{b{-}1\,b\,c{-}1\,1}}.
\end{equation}
In particular, $P_{\gamma_+}=P_J+O(\epsilon)$ and
$P_{\gamma_-}=O(\epsilon^2)$.
Since $\expval{n{-}1\,n\,n{+}1\,1}=-C'\epsilon^2P_2$,
we have $v=O(\epsilon^2)$ and
\begin{equation}
\frac{1-u-v+\Delta}{2\Delta}=1+O(\epsilon^2),
\qquad
\frac{1-u-v-\Delta}{2\Delta}=O(\epsilon^2).
\end{equation}
Using $\chi_{\alpha_\sigma}=\chi_{n+1}+x_\sigma\chi_1$,
the two Grassmann numerators are
\begin{equation}
\mathcal{N}_{1,\sigma}=\delta^{0|4}\!\left(
\begin{aligned}
&(\chi_{n+1}+x_\sigma\chi_1)
 \expval{b{-}1\,b\,c{-}1\,c}\\
&+\chi_{b-1}\expval{b\,c{-}1\,c\,\alpha_\sigma}
+\chi_b\expval{c{-}1\,c\,\alpha_\sigma\,b{-}1}\\
&+\chi_{c-1}\expval{c\,\alpha_\sigma\,b{-}1\,b}
+\chi_c\expval{\alpha_\sigma\,b{-}1\,b\,c{-}1}
\end{aligned}
\right).
\end{equation}
and
\begin{equation}
\mathcal{N}_{2,\sigma}=\delta^{0|4}\!\left(
\begin{aligned}
&\chi_{\gamma_\sigma}\expval{n{-}1\,n\,n{+}1\,1}
+\chi_{n-1}\expval{n\,n{+}1\,1\,\gamma_\sigma}\\
&+\chi_n\expval{n{+}1\,1\,\gamma_\sigma\,n{-}1}
+\chi_{n+1}\expval{1\,\gamma_\sigma\,n{-}1\,n}\\
&+\chi_1\expval{\gamma_\sigma\,n{-}1\,n\,n{+}1}
\end{aligned}
\right),
\end{equation}
where
\begin{equation}
\chi_{\gamma_\sigma}
=\chi_{c-1}
-\frac{\expval{b{-}1\,b\,c{-}1\,\alpha_\sigma}}
       {\expval{b{-}1\,b\,c\,\alpha_\sigma}}\chi_c.
\end{equation}
The collinear parametrization gives
\begin{equation}
\begin{aligned}
\expval{n{-}1\,n\,n{+}1\,1}
&=-C'\epsilon^2P_2,\\
\expval{n\,n{+}1\,1\,\gamma_\sigma}
&=\epsilon P_{\gamma_\sigma}
+C'\epsilon^2\expval{n\,2\,1\,\gamma_\sigma},\\
\expval{n{+}1\,1\,\gamma_\sigma\,n{-}1}
&=-P_{\gamma_\sigma}
+C'\epsilon^2\expval{2\,1\,\gamma_\sigma\,n{-}1},\\
\expval{1\,\gamma_\sigma\,n{-}1\,n}
&=P_{\gamma_\sigma},\\
\expval{\gamma_\sigma\,n{-}1\,n\,n{+}1}
&=-C\epsilon\tau P_{\gamma_\sigma}
+C'\epsilon^2\expval{\gamma_\sigma\,n{-}1\,n\,2}.
\end{aligned}
\end{equation}
After performing the fermionic integration with the measure $(\mathrm d^3\chi_{n+1})^A$, the numerator becomes
\begin{equation}
\begin{aligned}
&\int(\mathrm d^3\chi_{n+1})^A\,
\mathcal N_{1,\sigma}\,\mathcal N_{2,\sigma}\\
&=P_{\gamma_\sigma}^{\,3}\,
\delta^{0|4}\!\left(
\begin{aligned}
&\expval{b{-}1\,b\,c{-}1\,c}
 \bigl(\chi_n-\epsilon\chi_{n-1}
 +(x_\sigma+C\epsilon\tau)\chi_1\bigr)\\
&+\chi_{b-1}\expval{b\,c{-}1\,c\,\alpha_\sigma}
 +\chi_b\expval{c{-}1\,c\,\alpha_\sigma\,b{-}1}\\
&+\chi_{c-1}\expval{c\,\alpha_\sigma\,b{-}1\,b}
 +\chi_c\expval{\alpha_\sigma\,b{-}1\,b\,c{-}1}\\
&+\frac{C'\epsilon^2\expval{b{-}1\,b\,c{-}1\,c}}
        {P_{\gamma_\sigma}}
 \bigl(
 P_2\chi_{\gamma_\sigma}
 -\expval{n\,2\,1\,\gamma_\sigma}\chi_{n-1}\\
&\hspace{80pt}
 -\expval{2\,1\,\gamma_\sigma\,n{-}1}\chi_n
 -\expval{\gamma_\sigma\,n{-}1\,n\,2}\chi_1
 \bigr)
\end{aligned}
\right)\\
&\quad\times
\left[
\begin{aligned}
&P_{\gamma_\sigma}
 \bigl(\chi_{n+1}^A-\chi_n^A+\epsilon\chi_{n-1}^A
 -C\epsilon\tau\chi_1^A\bigr)\\
&+C'\epsilon^2\bigl(
 -P_2\chi_{\gamma_\sigma}^A
 +\expval{n\,2\,1\,\gamma_\sigma}\chi_{n-1}^A\\
&\hspace{65pt}
 +\expval{2\,1\,\gamma_\sigma\,n{-}1}\chi_n^A
 +\expval{\gamma_\sigma\,n{-}1\,n\,2}\chi_1^A
 \bigr)
\end{aligned}
\right].
\end{aligned}
\end{equation}
On the $\sigma=+$ branch, the limit $\epsilon\to0$ simplifies the delta function to
\begin{equation}
\begin{aligned} &\delta^{0|4}\bigg(\chi_n\expval{b{-}1\,b\,c{-}1\,c}
+\chi_{b-1}\expval{b\,c{-}1\,c\,n}+\chi_b\expval{c{-}1\,c\,n\,b{-}1}
+\chi_{c-1}\expval{c\,n\,b{-}1\,b}
+\chi_c\expval{n\,b{-}1\,b\,c{-}1}\bigg),
\end{aligned}
\end{equation}
which is the numerator of $[b{-}1\,b\,c{-}1\,c\,n]$.

On the minus branch $\sigma=-$, $\epsilon^2/P_{\gamma_-}$ is generically
finite and $\epsilon^2P_{\gamma_-}^3=O(\epsilon^8)$.
Thus the integrated numerators are $O(\epsilon^2)$ and
$O(\epsilon^8)$, respectively.

The five-bracket denominators in \eqref{f4mb} are
\begin{equation}
\begin{aligned}
\mathcal D_{1,\sigma}
={}&
\expval{\alpha_\sigma\,b{-}1\,b\,c{-}1}
\expval{b{-}1\,b\,c{-}1\,c}
\expval{b\,c{-}1\,c\,\alpha_\sigma}\\
&\times
\expval{c{-}1\,c\,\alpha_\sigma\,b{-}1}
\expval{c\,\alpha_\sigma\,b{-}1\,b},\\
\mathcal D_{2,\sigma}
={}&
\expval{\gamma_\sigma\,n{-}1\,n\,n{+}1}
\expval{n{-}1\,n\,n{+}1\,1}
\expval{n\,n{+}1\,1\,\gamma_\sigma}\\
&\times
\expval{n{+}1\,1\,\gamma_\sigma\,n{-}1}
\expval{1\,\gamma_\sigma\,n{-}1\,n}.
\end{aligned}
\end{equation}
The first denominator has a generically nonzero finite limit
on both branches. The second has factors
\begin{equation}
\begin{aligned}
\expval{\gamma_\sigma\,n{-}1\,n\,n{+}1}
&=-C\epsilon\tau P_{\gamma_\sigma}
+C'\epsilon^2\expval{\gamma_\sigma\,n{-}1\,n\,2},\\
\expval{n{-}1\,n\,n{+}1\,1}
&=-C'\epsilon^2P_2,\\
\expval{n\,n{+}1\,1\,\gamma_\sigma}
&=\epsilon P_{\gamma_\sigma}
+C'\epsilon^2\expval{n\,2\,1\,\gamma_\sigma},\\
\expval{n{+}1\,1\,\gamma_\sigma\,n{-}1}
&=-P_{\gamma_\sigma}
+C'\epsilon^2\expval{2\,1\,\gamma_\sigma\,n{-}1},\\
\expval{1\,\gamma_\sigma\,n{-}1\,n}
&=P_{\gamma_\sigma}
\end{aligned}
\label{eq:fm-denominator-factors}
\end{equation}
and
\begin{equation}
\mathcal D_{2,+}=-CC'\tau\epsilon^4P_2P_J^4+O(\epsilon^5),\qquad \mathcal{D}_{2,-}=O(\epsilon^{10}).
\label{eq:fm-plus-denominator}
\end{equation}
Combining the numerator, scalar prefactor, and denominator yields
\begin{equation}
\int(\mathrm d^3\chi_{n+1})^A f^-_{1,b,c,n}
=O(\epsilon^{8+2-10})=O(1).
\label{eq:fm-minus-density}
\end{equation}
The measure
$\epsilon\,\mathrm d\epsilon$ therefore gives zero residue.
For the other branch, the first delta function and its denominator tend to
$[b{-}1\,b\,c{-}1\,c\,n]$, while the scalar prefactor tends to one.
Thus
\begin{equation}
\begin{aligned}
\int(\mathrm d^3\chi_{n+1})^A f^+_{1,b,c,n}
&=-\frac{[b{-}1\,b\,c{-}1\,c\,n]}
        {C\tau\epsilon^2P_2P_J}
\Bigl(
P_J\chi_2^A-P_2\chi_J^A
+\expval{n\,2\,1\,J}\chi_{n-1}^A\\
&\hspace{130pt}
+\expval{2\,1\,J\,n{-}1}\chi_n^A
+\expval{J\,n{-}1\,n\,2}\chi_1^A
\Bigr)
+O(\epsilon^{-1}).
\end{aligned}
\label{eq:fm-plus-density-explicit}
\end{equation}
The pole is at most $\epsilon^{-2}$, so subleading terms
in the bosonic measure do not contribute.

The expression in parentheses in \eqref{eq:fm-plus-density-explicit} can be simplified using the relation
\begin{equation}
\begin{aligned}
\bar Q_a^A\log\frac{P_2}{P_J}
={}&-\frac{(\bar n)_a}{P_2P_J}
\Bigl(
P_J\chi_2^A-P_2\chi_J^A
+\expval{n\,2\,1\,J}\chi_{n-1}^A\\
&\hspace{82pt}
+\expval{2\,1\,J\,n{-}1}\chi_n^A
+\expval{J\,n{-}1\,n\,2}\chi_1^A
\Bigr)+\frac{P_2}{P_J}\bar{Q}_a^A\frac{\expval{b-1bc-1n}}{\expval{b-1bcn}}.
\end{aligned}
\label{eq:fm-explicit-Qbar-log}
\end{equation}
The last term on the RHS vanishes after multiplication by the Yangian invariant $[b-1bc-1cn]$ because it lies in the kernel.
Including the bosonic measure, we have
\begin{equation}
\begin{aligned}
&(\mathrm d^2Z_{n+1})_a
\int(\mathrm d^3\chi_{n+1})^A f^+_{1,b,c,n}\\
&=\frac{\mathrm d\epsilon}{\epsilon}
\wedge\mathrm d_\tau\log\tau\,
[b{-}1\,b\,c{-}1\,c\,n]\,
\bar Q_a^A\log\frac{P_2}{P_J}
+\text{terms regular in }\epsilon.
\end{aligned}
\end{equation}
Finally, we derive the result of the collinear operation \eqref{xemeasure} for the case in \eqref{f4mb}.
\begin{equation}
\begin{aligned}
&f^-_{1,b,c,n}\,\to\,0\\
&f^+_{1,b,c,n}\,\to\,[b{-}1\,b\,c{-}1\,c\,n]\,
\mathrm d_\tau\log\tau\,
\bar Q_a^A\log\frac{P_2}{P_J}.
\end{aligned}
\label{eq:fm-individual-collinear-images}
\end{equation}
Suppressing the indices a and A, we find
\begin{equation}
\begin{aligned}
f^+_{1,b,c,n}-f^-_{1,b,c,n}
\to{}&[b{-}1\,b\,c{-}1\,c\,n]\,
\mathrm d_\tau\log\tau\,\bar Q\log
\frac{
\expval{\bar n\,2}\expval{b\,c{-}1\,c\,n}
}{
\expval{\bar n\,(c{-}1\,c)\cap(b{-}1\,b\,n)}}.
\end{aligned}
\label{eq:fm-direct-difference-result}
\end{equation}
Since the minus brach vanishes under the collinear operation, the branch sum has the same image
for this placement. Moreover, because the $\sigma=-$ branch vanishes after the collinear integral, $f^+_{1,b,c,n}+f^-_{1,b,c,n}$ has the same result as that in \eqref{eq:fm-direct-difference-result}.
Other placements and boundary cases are
listed in the ancillary file.

\section{The normalization contribution}
In our convention the one-loop BDS-like normalized MHV
amplitude is $\mathcal E_{n,0}^{(1)}=-Y_n$. This fixes the
relative sign in the following expression, obtained from
Eqs.~(4.1)--(4.3) of Ref.~\cite{GMSV} on a common analytic
branch,
\begin{equation}
\begin{aligned}
 \bar Q_a^A Y_n
 =&-\sum_{i=1}^{n}\sum_{j=i+3}^{i+n-3}
 \log \frac{
   \expval{i-1\,i\,j\,j+1}
   \expval{i\,i+1\,j-1\,j}
 }{
   \expval{i-1\,i\,j-1\,j}
   \expval{i\,i+1\,j\,j+1}
 }\,
 \bar Q_a^A\log\langle i-1\,i\,i+1\,j\rangle\\
 &+\sum_{i=1}^{n}H_i(n)\,
 \bar Q_a^A\log\langle i\,i+1\,i+2\,i+3\rangle.
\end{aligned}
\label{QY}
\end{equation}
To express the frozen coefficients directly in momentum twistors, define
\begin{equation}
 s_{i,i+1,\ldots,j}:=\langle i-1\,i\,j\,j+1\rangle.
\end{equation}
Here $s_{i,\ldots,j}$ denotes the Pl\"ucker coordinate
representing the corresponding Mandelstam invariant with the
infinity-twistor factors suppressed. These factors cancel in
the full dual-conformal expression~\cite{GMSV}. Writing the
first entries as logarithms gives
\begin{align}
 H_i(4k+1)
 ={}&\sum_{j=1}^{k-1}
 \log\!\left(s_{i+4j,i+4j+1}\,
                   s_{i-4j+2,i-4j+3}\right)
 -\sum_{j=1}^{k-2}
 \log\!\left(s_{i+4j+2,i+4j+3}\,
                   s_{i-4j,i-4j+1}\right)\notag\\
 &+\log\frac{s_{i-1,i}\,s_{i+3,i+4}}
 {s_{i-3,i-2}\,s_{i,i+1,i+2}\,
  s_{i+1,i+2,i+3}\,s_{i+5,i+6}},
 \label{eq:s-H-odd-one}\\[4pt]
 H_i(4k+2)
 ={}&\sum_{j=1}^{k}\log s_{i+4j,i+4j+1}
 -\sum_{j=1}^{k-1}\log s_{i+4j+2,i+4j+3}
 +\log\frac{s_{i+1,i+2}}
 {s_{i,i+1,i+2}\,s_{i+1,i+2,i+3}},
 \label{eq:s-H-even}\\[4pt]
 H_i(4k+3)
 ={}&\sum_{j=1}^{k}
 \log\!\left(s_{i+4j,i+4j+1}\,
                   s_{i-4j+2,i-4j+3}\right)
 -\sum_{j=1}^{k-1}
 \log\!\left(s_{i+4j+2,i+4j+3}\,
                   s_{i-4j,i-4j+1}\right)\notag\\
 &+\log\frac{s_{i+1,i+2}^{\,2}}
 {s_{i-1,i}\,s_{i,i+1,i+2}\,
  s_{i+1,i+2,i+3}\,s_{i+3,i+4}}.
 \label{eq:s-H-odd-three}
\end{align}
All labels are cyclic, and empty sums vanish. Each $H_i(n)$
multiplies a frozen last entry in \eqref{QY}. We therefore need only match the
first line of \eqref{QY} against the nonfrozen part of the subtraction.

\section{Collinear residues of the tree amplitude}
\label{sec:tree}
We evaluate the tree subtraction with the same endpoint
regulators as the source. Inserting the NMHV tree expansion
into \eqref{Theta} gives
\begin{equation}
    \begin{aligned}
        \Theta_{\nu}&=R^{(\nu)}_{n,1}\sum_{\text{cyc}}\left[\operatorname*{Res}_{\epsilon=0}
\int_0^\infty
\left(d^{2|3}\mathcal Z_{n+1}\right)_a^AR^{\rm tree}_{n+1,1}\right]\\
&=R^{(\nu)}_{n,1}\sum_{\text{cyc}}\left[\operatorname*{Res}_{\epsilon=0}
\int_0^\infty
\left(\mathrm d^{2|3}\mathcal Z_{n+1}\right)_a^A
\sum_{i=2}^{n-2}\sum_{j=i+2}^{n}[1\,i\,i{+}1\,j\,j{+}1]\right].
\label{Thetaeq}
    \end{aligned}
\end{equation}
Only five-brackets containing both $n$ and $n+1$ contribute
to the collinear residue. This selects $j=n$, so under the
residue we may replace
\begin{equation}
 \sum_{i=2}^{n-2}\sum_{j=i+2}^{n}
 [1\,i\,i{+}1\,j\,j{+}1]\ \longrightarrow\
 \sum_{i=2}^{n-2}[1\,i\,i{+}1\,n\,n{+}1].
\end{equation}
The relevant limiting cases of \eqref{NMHVresult} are~\cite{HLZ}
\begin{equation}
\begin{aligned}
\operatorname*{Res}_{\epsilon=0}
\int_{0}^{\infty}
\left(d^{2|3}\mathcal Z_{n+1}\right)_a^A
[i\,j\,n-1\,n\,n+1]
&=
\int_{0}^{\infty} d_\tau\log
\frac{\langle X\,i\,j\rangle}
     {\langle X\,n-2\,n-1\rangle}
\,\bar Q_a^A\log
\frac{\langle\bar n\,j\rangle}
     {\langle\bar n\,i\rangle},
\\[6pt]
\operatorname*{Res}_{\epsilon=0}
\int_{0}^{\infty}
\left(d^{2|3}\mathcal Z_{n+1}\right)_a^A
[i\,j\,n\,n+1\,1]
&=
\int_{0}^{\infty} d_\tau\log
\frac{\langle X\,i\,j\rangle}
     {\langle X\,1\,2\rangle}
\,\bar Q_a^A\log
\frac{\langle\bar n\,j\rangle}
     {\langle\bar n\,i\rangle},
\\[6pt]
\operatorname*{Res}_{\epsilon=0}
\int_{0}^{\infty}
\left(d^{2|3}\mathcal Z_{n+1}\right)_a^A
[i\,n-1\,n\,n+1\,1]
&=
\int_{0}^{\infty} d_\tau\log
\frac{\langle X\,n-2\,n-1\rangle}
     {\langle X\,1\,2\rangle}
\,\bar Q_a^A\log
\frac{\langle\bar n\,2\rangle}
     {\langle\bar n\,i\rangle}.
\end{aligned}
\end{equation}
For this tree expansion we need only the last two identities.
For the insertion between $n$ and $1$, abbreviate
$q_i=\bar Q_a^A\log\langle\bar n\,i\rangle$ and
$D_i(\tau)=\langle X\,i\,i{+}1\rangle$.
Separating the term $i=n-2$ gives
\begin{equation}
 \Theta^{(\ell)}=R^{(\ell)}_{n,1}\sum_{\rm cyc}\left[
 \sum_{i=2}^{n-3}(q_{i+1}-q_i)
 \int_\delta^\Lambda\mathrm d_\tau\log\frac{D_i}{D_1}
 +(q_2-q_{n-2})
 \int_\delta^\Lambda\mathrm d_\tau\log\frac{D_{n-2}}{D_1}
 \right],
\end{equation}
where $\delta$ and $\Lambda$ are the IR and UV regulators.

Since $q_2-q_{n-2}=-\sum_{i=2}^{n-3}(q_{i+1}-q_i)$,
the two integrals combine into
$\int_\delta^\Lambda\mathrm d_\tau\log(D_i/D_{n-2})$.
Define the Pl\"ucker coordinates
$A_i=\langle n{-}1\,n\,i\,i{+}1\rangle$ and
$B_i=\langle n\,1\,i\,i{+}1\rangle$.
Then $D_i=-(A_i+C\tau B_i)$ and $A_{n-2}=0$.
For $2\leq i\leq n-3$ the integral is
\[
 \int_\delta^\Lambda\mathrm d_\tau\log\frac{D_i}{D_{n-2}}
 =\log\frac{\Lambda C B_i}{A_i}
  -\log\frac{\Lambda}{\delta}+o(1)
 =-\log\frac{A_i}{\delta C B_i}+o(1),
\]
where $C=\frac{A_2}{B_2}$.
Here $o(1)$ vanishes as $\delta\to0$ and $\Lambda\to\infty$.
The upper endpoint has cancelled. Writing
$E_i=\log(A_i/(\delta C B_i))$, we obtain, up to terms that
vanish with the regulators,
\begin{equation}
 \Theta^{(\ell)}=-R_{n,1}^{(\ell)}
 \sum_{\rm cyc}\sum_{i=2}^{n-3}(q_{i+1}-q_i)E_i.
 \label{theta-IR}
\end{equation}
Collecting the coefficient of each $q_i$ gives
\begin{equation}
\begin{aligned}
 \sum_{i=2}^{n-3}(q_{i+1}-q_i)E_i
 &=\sum_{i=3}^{n-3}(E_{i-1}-E_i)q_i
   +E_{n-3}q_{n-2}-E_2q_2\\
 &=\sum_{i=3}^{n-3}\log\frac{A_{i-1}B_i}{B_{i-1}A_i}\,q_i
  +\log\frac{A_{n-3}B_2}{A_2 B_{n-3}}\,q_{n-2}
  +\log\delta\,(q_2-q_{n-2}).
 \label{boundary term}
\end{aligned}
\end{equation}
The last two coordinates
$\langle\bar n\,2\rangle$ and $\langle\bar n\,n{-}2\rangle$
are consecutive minors related, up to sign, by a cyclic shift.
Thus $\sum_{\rm cyc}(q_2-q_{n-2})=0$, and the lower endpoint
cancels as well. Inserting \eqref{boundary term} into
\eqref{theta-IR} yields
\begin{equation}
 \Theta^{(\ell)}=R^{(\ell)}_{n,1}\sum_{\rm cyc}\left[
 \sum_{i=3}^{n-3}\log\frac{A_iA_{i-1}}{B_{i-1}B_i}\,q_i
 -\log\frac{B_{n-3}B_2}{A_2 A_{n-3}}\,q_{n-2}
 \right].
\end{equation}
Only the first sum involves nonfrozen letters. Denote the edge
of insertion by $(j,j+1)$ and define
\[
 u_{j,i}=
 \frac{\langle j{-}1\,j\,i\,i{+}1\rangle
       \langle j\,j{+}1\,i{-}1\,i\rangle}
      {\langle j{-}1\,j\,i{-}1\,i\rangle
       \langle j\,j{+}1\,i\,i{+}1\rangle}.
\]
The nonfrozen part of the tree integral is therefore
\begin{equation}
 \left.\Theta^{(\ell)}\right|_{\rm nonfrozen}
 =R^{(\ell)}_{n,1}
 \sum_{j=1}^n\sum_{i=j+3}^{j+n-3}
 \log u_{j,i}\,\bar Q_a^A\log\langle j{-}1\,j\,j{+}1\,i\rangle.
\end{equation}
Interchanging $i$ and $j$ in the first sum of \eqref{QY}
gives exactly the same expression with opposite sign after
multiplication by $R^{(\nu)}_{n,1}$. Thus the combination in
\eqref{QbarBDSlike} reduces to
\begin{equation}
\begin{aligned}
 -\Theta^{(\nu)}-R^{(\ell)}_{n,1}\bar Q_a^A Y_n
 =R^{(\ell)}_{n,1}\Biggl[
 &\sum_{\rm cyc}\log\frac{A_{n-3}B_2}{A_2 B_{n-3}}\,
              \bar Q_a^A\log\langle\bar n\,n{-}2\rangle\\
 &-\sum_{i=1}^n H_i(n)\,
 \bar Q_a^A\log\langle i\,i{+}1\,i{+}2\,i{+}3\rangle
 \Biggr].
\end{aligned}
\end{equation}
Both sums have only frozen final letters. The cancellation
holds for each $\ell$ because $R^{(\ell)}_{n,1}$ is independent
of the insertion and multiplies both contributions.
\section{Perturbative normalization}
\label{sec:perturbative}

To derive \eqref{QbarBDSlike}, we differentiate the BDS-like
normalization in \eqref{eq:letter-normalizations} and use the
Ward identity \eqref{eq:letter-ward},
\begin{equation}
\begin{aligned}
\bar{Q}_a^A\mathcal{E}_{n,1}
&=
\bar{Q}_a^A
\left[e^{-\frac14\Gamma_{\text{cusp}}Y_n}R_{n,1}\right]
\\
&=
e^{-\frac14\Gamma_{\text{cusp}}Y_n}
\left[
\bar{Q}_a^A R_{n,1}
-\frac14\Gamma_{\text{cusp}}R_{n,1}\bar{Q}_a^A Y_n
\right]
\\
&=
e^{-\frac14\Gamma_{\text{cusp}}Y_n}
\frac14\Gamma_{\text{cusp}}
\Biggl\{
\operatorname*{Res}_{\epsilon=0}
\int_0^\infty
\left(d^{2|3}\mathcal{Z}_{n+1}\right)_a^A
\\[-2pt]
&\hspace{3em}\times
\left[
R_{n+1,2}
-R_{n,1}R^{\rm tree}_{n+1,1}
\right]
+\text{cyc}
-R_{n,1}\bar{Q}_a^A Y_n
\Biggr\}.
\end{aligned}
\label{S31}
\end{equation}
The cyclic sum acts only on the collinear integral. We expand
both normalized amplitudes in the same coupling,
\begin{equation}
\begin{aligned}
\mathcal{E}_{n,k}
&=\sum_{\ell=0}^{\infty}
g^{2\ell}\mathcal{E}^{(\ell)}_{n,k},
\\
R_{n,k}
&=\sum_{\ell=0}^{\infty}
g^{2\ell}R^{(\ell)}_{n,k},
\qquad
g^2=\frac{g_{\rm YM}^2N_c}{16\pi^2}.
\end{aligned}
\end{equation}
At order $\ell$ let the source and tree subtraction be
\begin{equation}
\begin{aligned}
\Phi^{(\ell)}
&=
\operatorname*{Res}_{\epsilon=0}
\int_0^\infty
\left(d^{2|3}\mathcal{Z}_{n+1}\right)_a^A
R^{(\ell)}_{n+1,2}
+\text{cyc},
\\
\Theta^{(\ell)}
&=
R^{(\ell)}_{n,1}
\left[
\operatorname*{Res}_{\epsilon=0}
\int_0^\infty
\left(d^{2|3}\mathcal{Z}_{n+1}\right)_a^A
R^{\rm tree}_{n+1,1}
\right]
+\text{cyc}.
\end{aligned}
\end{equation}
We use a common regulator for $\Phi_\ell$ and $\Theta_\ell$
and remove it after combining the terms. Suppressing the
indices on $\bar QY_n$, we can write \eqref{S31} as
\begin{equation}
\begin{aligned}
\bar{Q}_a^A\mathcal{E}_{n,1}
&=
e^{-\frac14\Gamma_{\text{cusp}}Y_n}
\frac14\Gamma_{\text{cusp}}
\sum_{\ell=0}^{\infty}g^{2\ell}
\left(
\Phi^{(\ell)}-\Theta^{(\ell)}
-R^{(\ell)}_{n,1}\bar{Q}Y_n
\right).
\end{aligned}
\label{QRBDSlikeexpand}
\end{equation}

The cusp anomalous dimension has the expansion~\cite{BES}
\begin{equation}
\begin{aligned}
\frac14\Gamma_{\text{cusp}}
&=
\sum_{\ell=1}^{\infty}g^{2\ell}\alpha^{(\ell)}=
g^2-\frac{\pi^2}{3}g^4
+\frac{11\pi^4}{45}g^6+O(g^8).
\end{aligned}
\label{Gammaexp}
\end{equation}
It is convenient to write
\begin{equation}
W^{(\ell)}
=
\Phi^{(\ell)}-\Theta^{(\ell)}
-R^{(\ell)}_{n,1}\bar{Q}Y_n,
\end{equation}
and collect the normalization factors into
\begin{equation}
e^{-\frac14\Gamma_{\text{cusp}}Y_n}
\frac14\Gamma_{\text{cusp}}
=
\sum_{\ell=1}^{\infty}g^{2\ell}c^{(\ell)}(Y_n).
\end{equation}
In particular,
\begin{equation}
\begin{aligned}
c^{(1)}(Y_n)&=1,
\\
c^{(2)}(Y_n)&=-Y_n-\frac{\pi^2}{3},
\\
c^{(3)}(Y_n)&=
\frac12Y_n^2+\frac{2\pi^2}{3}Y_n
+\frac{11\pi^4}{45}.
\end{aligned}
\end{equation}
The right-hand side of \eqref{QRBDSlikeexpand} therefore reads
\begin{equation}
\begin{aligned}
&
\left[
\sum_{\ell=1}^{\infty}g^{2\ell}c^{(\ell)}(Y_n)
\right]
\left[
\sum_{\ell'=0}^{\infty}g^{2\ell'}W^{(\ell')}
\right]
\\
&\qquad=
\sum_{m=1}^{\infty}g^{2m}
\sum_{\substack{\ell+\ell'=m\\ \ell\geq1,\ \ell'\geq0}}
c^{(\ell)}(Y_n)W^{(\ell')}.
\end{aligned}
\end{equation}
Comparing coefficients of $g^{2\ell}$ with
\begin{equation}
\bar{Q}_a^A\mathcal{E}_{n,1}
=
\sum_{\ell=0}^{\infty}
g^{2\ell}\bar{Q}_a^A\mathcal{E}^{(\ell)}_{n,1}
\end{equation}
gives \eqref{QbarBDSlike} at every order $\ell\geq1$,
\begin{equation}
\begin{aligned}
\bar{Q}_a^A\mathcal{E}^{(L)}_{n,1}
&=
\sum_{\substack{\ell+\ell'=L\\ \ell\geq1,\ \ell'\geq0}}
c^{(\ell)}(Y_n)W^{(\ell')}
\\
&=
\sum_{\substack{\ell+\ell'=L\\ \ell\geq1,\ \ell'\geq0}}
c^{(\ell)}(Y_n)
\left[
\Phi^{(\ell')}-\Theta^{(\ell')}
-R^{(\ell')}_{n,1}\bar{Q}Y_n
\right].
\end{aligned}
\end{equation}

\begin{thebibliography}{31}
\bibitem{GSVV}
A.~B.~Goncharov, M.~Spradlin, C.~Vergu, and A.~Volovich,
Classical polylogarithms for amplitudes and Wilson loops,
\href{https://doi.org/10.1103/PhysRevLett.105.151605}{Phys. Rev. Lett. \textbf{105}, 151605 (2010)},
\href{https://arxiv.org/abs/1006.5703}{\mbox{arXiv:1006.5703}}.

\bibitem{DDH}
L.~J.~Dixon, J.~M.~Drummond, and J.~M.~Henn,
Bootstrapping the three-loop hexagon,
\href{https://doi.org/10.1007/JHEP11(2011)023}{JHEP \textbf{11}, 023 (2011)},
\href{https://arxiv.org/abs/1108.4461}{\mbox{arXiv:1108.4461}}.

\bibitem{DPS}
J.~M.~Drummond, G.~Papathanasiou, and M.~Spradlin,
A symbol of uniqueness: The cluster bootstrap for the 3-loop MHV heptagon,
\href{https://doi.org/10.1007/JHEP03(2015)072}{JHEP \textbf{03}, 072 (2015)},
\href{https://arxiv.org/abs/1412.3763}{\mbox{arXiv:1412.3763}}.

\bibitem{SteinmannReview}
S.~Caron-Huot, L.~J.~Dixon, J.~M.~Drummond, F.~Dulat, J.~Foster,
{\"O}.~G\"urdo\u{g}an, M.~von Hippel, A.~J.~McLeod, and G.~Papathanasiou,
The Steinmann cluster bootstrap for $\mathcal N=4$ super Yang--Mills amplitudes,
\href{https://doi.org/10.22323/1.376.0003}{PoS \textbf{CORFU2019}, 003 (2020)},
\href{https://arxiv.org/abs/2005.06735}{\mbox{arXiv:2005.06735}}.

\bibitem{SAGEXBootstrap}
G.~Papathanasiou,
The SAGEX review on scattering amplitudes, chapter 5:
Analytic bootstraps for scattering amplitudes and beyond,
\href{https://doi.org/10.1088/1751-8121/ac7e8e}{J. Phys. A \textbf{55}, 443006 (2022)},
\href{https://arxiv.org/abs/2203.13016}{\mbox{arXiv:2203.13016}}.

\bibitem{DL8}
L.~J.~Dixon and Y.-T.~Liu,
An eight loop amplitude via antipodal duality,
\href{https://doi.org/10.1007/JHEP09(2023)098}{JHEP \textbf{09}, 098 (2023)},
\href{https://arxiv.org/abs/2308.08199}{\mbox{arXiv:2308.08199}}.

\bibitem{HJLL}
S.~He, X.~Jiang, X.~Li, and J.~Liu,
Heptagon symbols at five loops and all-loop sequences,
\href{https://arxiv.org/abs/2511.09669}{\mbox{arXiv:2511.09669}}.

\bibitem{QCD6}
S.~Carr\^olo, D.~Chicherin, J.~Henn, Q.~Yang, and Y.~Zhang,
Bootstrapping six-gluon QCD amplitudes,
\href{https://doi.org/10.1103/k237-8ccq}{Phys. Rev. Lett. \textbf{136}, 181602 (2026)},
\href{https://arxiv.org/abs/2510.20565}{\mbox{arXiv:2510.20565}}.

\bibitem{QCD6All}
S.~Carr\^olo, D.~Chicherin, J.~M.~Henn, Q.~Yang, and Y.~Zhang,
Bootstrapping two-loop six-gluon amplitudes in QCD,
\href{https://arxiv.org/abs/2606.27801}{\mbox{arXiv:2606.27801}}.

\bibitem{GGSVV}
J.~Golden, A.~B.~Goncharov, M.~Spradlin, C.~Vergu, and A.~Volovich,
Motivic amplitudes and cluster coordinates,
\href{https://doi.org/10.1007/JHEP01(2014)091}{JHEP \textbf{01}, 091 (2014)},
\href{https://arxiv.org/abs/1305.1617}{\mbox{arXiv:1305.1617}}.

\bibitem{SteinmannBoot}
S.~Caron-Huot, L.~J.~Dixon, A.~McLeod, and M.~von Hippel,
Bootstrapping a five-loop amplitude using Steinmann relations,
\href{https://doi.org/10.1103/PhysRevLett.117.241601}{Phys. Rev. Lett. \textbf{117}, 241601 (2016)},
\href{https://arxiv.org/abs/1609.00669}{\mbox{arXiv:1609.00669}}.

\bibitem{DFG}
J.~Drummond, J.~Foster, and {\"O}.~G\"urdo\u{g}an,
Cluster adjacency properties of scattering amplitudes,
\href{https://doi.org/10.1103/PhysRevLett.120.161601}{Phys. Rev. Lett. \textbf{120}, 161601 (2018)},
\href{https://arxiv.org/abs/1710.10953}{\mbox{arXiv:1710.10953}}.

\bibitem{DFGBeyond}
J.~Drummond, J.~Foster, and {\"O}.~G\"urdo\u{g}an,
Cluster adjacency beyond MHV,
\href{https://doi.org/10.1007/JHEP03(2019)086}{JHEP \textbf{03}, 086 (2019)},
\href{https://arxiv.org/abs/1810.08149}{\mbox{arXiv:1810.08149}}.

\bibitem{MSSV}
J.~Mago, A.~Schreiber, M.~Spradlin, and A.~Volovich,
A note on one-loop cluster adjacency in $\mathcal N=4$ SYM,
\href{https://doi.org/10.1007/JHEP01(2021)084}{JHEP \textbf{01}, 084 (2021)},
\href{https://arxiv.org/abs/2005.07177}{\mbox{arXiv:2005.07177}}.

\bibitem{ABP}
A.-K.~Angelopoulou, R.~Britto, and M.~Parisi,
Landau and cluster structures of one-loop amplitudes in $\mathcal N=4$ SYM
in dimensional regularization,
\href{https://arxiv.org/abs/2609.05716}{\mbox{arXiv:2609.05716 (2026)}}.

\bibitem{GP}
{\"O}.~G\"urdo\u{g}an and M.~Parisi,
Cluster patterns in Landau and leading singularities via the amplituhedron,
\href{https://doi.org/10.4171/AIHPD/155}{Ann. Inst. Henri Poincar\'e D
\textbf{10}, 299 (2023)},
\href{https://arxiv.org/abs/2005.07154}{\mbox{arXiv:2005.07154}}.

\bibitem{ClusterTiles}
C.~Even-Zohar, T.~Lakrec, M.~Parisi, M.~Sherman-Bennett,
R.~Tessler, and L.~Williams,
Cluster algebras and tilings for the $m=4$ amplituhedron,
\href{https://arxiv.org/abs/2310.17727}{\mbox{arXiv:2310.17727}}.

\bibitem{CH11}
S.~Caron-Huot,
Superconformal symmetry and two-loop amplitudes in planar $\mathcal N=4$
super Yang--Mills,
\href{https://doi.org/10.1007/JHEP12(2011)066}{JHEP \textbf{12}, 066 (2011)},
\href{https://arxiv.org/abs/1105.5606}{\mbox{arXiv:1105.5606}}.

\bibitem{CHH}
S.~Caron-Huot and S.~He,
Jumpstarting the all-loop S-matrix of planar $N=4$ super Yang--Mills,
\href{https://doi.org/10.1007/JHEP07(2012)174}{JHEP \textbf{07}, 174 (2012)},
\href{https://arxiv.org/abs/1112.1060}{\mbox{arXiv:1112.1060}}.

\bibitem{HLZ}
S.~He, Z.~Li, and C.~Zhang,
The symbol and alphabet of two-loop NMHV amplitudes from $\bar Q$ equations,
\href{https://doi.org/10.1007/JHEP03(2021)278}{JHEP \textbf{03}, 278 (2021)},
\href{https://arxiv.org/abs/2009.11471}{\mbox{arXiv:2009.11471}}.

\bibitem{EH}
H.~Elvang and Y.-t.~Huang,
Scattering Amplitudes,
\href{https://arxiv.org/abs/1308.1697}
{arXiv:1308.1697 [hep-th]} (2013).

\bibitem{BDS}
Z.~Bern, L.~J.~Dixon and V.~A.~Smirnov,
Iteration of planar amplitudes in maximally supersymmetric
Yang--Mills theory at three loops and beyond,
Phys. Rev. D \textbf{72} (2005), 085001,
\href{https://arxiv.org/abs/hep-th/0505205}
{arXiv:hep-th/0505205}.

\bibitem{GMSV}
J.~Golden, A.~J.~McLeod, M.~Spradlin, and A.~Volovich,
The Sklyanin bracket and cluster adjacency at all multiplicity,
\href{https://doi.org/10.1007/JHEP03(2019)195}{JHEP \textbf{03}, 195 (2019)},
\href{https://arxiv.org/abs/1902.11286}{\mbox{arXiv:1902.11286}}.

\bibitem{BES}
N.~Beisert, B.~Eden and M.~Staudacher,
Transcendentality and Crossing,
J. Stat. Mech. \textbf{2007} (2007), P01021,
\href{https://arxiv.org/abs/hep-th/0610251}
{arXiv:hep-th/0610251}.

\bibitem{ABCHT}
N.~Arkani-Hamed, J.~L.~Bourjaily, F.~Cachazo, S.~Caron-Huot, and J.~Trnka,
The all-loop integrand for scattering amplitudes in planar $\mathcal N=4$ SYM,
\href{https://doi.org/10.1007/JHEP01(2011)041}{JHEP \textbf{01}, 041 (2011)},
\href{https://arxiv.org/abs/1008.2958}{\mbox{arXiv:1008.2958}}.

\bibitem{Scott}
J.~S.~Scott, Grassmannians and cluster algebras,
\href{https://arxiv.org/abs/math/0311148}{arXiv:math/0311148}.

\bibitem{OPS}
S.~Oh, A.~Postnikov, and D.~E.~Speyer,
Weak separation and plabic graphs,
\href{https://doi.org/10.1112/plms/pdu052}{Proc. Lond. Math. Soc.
\textbf{110}, 721 (2015)},
\href{https://arxiv.org/abs/1109.4434}{\mbox{arXiv:1109.4434}}.

\bibitem{MSSV19}
J.~Mago, A.~Schreiber, M.~Spradlin, and A.~Volovich,
Yangian invariants and cluster adjacency in $\mathcal N=4$ Yang--Mills,
\href{https://doi.org/10.1007/JHEP10(2019)099}{JHEP \textbf{10}, 099 (2019)},
\href{https://arxiv.org/abs/1906.10682}{\mbox{arXiv:1906.10682}}.

\bibitem{PositiveGrassmannian}
N.~Arkani-Hamed, J.~L.~Bourjaily, F.~Cachazo, A.~B.~Goncharov,
A.~Postnikov, and J.~Trnka,
Scattering amplitudes and the positive Grassmannian,
\href{https://arxiv.org/abs/1212.5605}{\mbox{arXiv:1212.5605}}.

\bibitem{HLY}
S.~He, Z.~Li, and Q.~Yang,
Comments on all-loop constraints for scattering amplitudes and Feynman integrals,
\href{https://doi.org/10.1007/JHEP01(2022)073}{JHEP \textbf{01}, 073 (2022)},
\href{https://arxiv.org/abs/2108.07959}{\mbox{arXiv:2108.07959}}.

\bibitem{LZ}
Z.~Li and C.~Zhang,
The three-loop MHV octagon from $\bar{Q}$ equations,
J. High Energy Phys. \textbf{12} (2021), 113,
\href{https://arxiv.org/abs/2110.00350}
{arXiv:2110.00350 [hep-th]}.
\end{thebibliography}
\end{document}